%% file: main.tex
\documentclass[10pt,letterpaper]{article}
\usepackage{iftex}
\newif\ifhtmlmode\htmlmodefalse
\ifXeTeX\else\ifLuaTeX\else\htmlmodetrue\fi\fi
\makeatletter
\@ifundefined{iflatexml}{%
  \IfFileExists{latexml.sty}{\usepackage{latexml}}{}%
}{}
\@ifundefined{iflatexml}{\newif\iflatexml\latexmlfalse}{}
\makeatother
\iflatexml\htmlmodetrue\fi
\newif\ifanon\anonfalse

\ifhtmlmode
\usepackage{amsmath,amssymb,amsthm,booktabs,graphicx,xcolor,caption}
\else
\usepackage[top=0.80in,bottom=0.76in,left=0.74in,right=0.74in,headsep=14pt,headheight=14pt,footskip=26pt]{geometry}
\usepackage{amsmath,amsthm}
\usepackage{fontspec}
\usepackage{unicode-math}
\usepackage{booktabs,graphicx,xcolor,multicol,fancyhdr,caption}
\fi
\usepackage[numbers,sort&compress]{natbib}
\usepackage[unicode]{hyperref}
\definecolor{ink}{HTML}{172235}
\definecolor{blue}{HTML}{1D59CA}
\definecolor{orange}{HTML}{B94A15}
\definecolor{teal}{HTML}{127369}
\definecolor{plum}{HTML}{5B3EA6}
\definecolor{slate}{HTML}{485974}
\definecolor{paper}{HTML}{F3F7FD}
\hypersetup{colorlinks=true,allcolors=blue,pdftitle={PrefixSplat — Shared Level of Detail for Multi-Camera Gaussian Splatting},pdfauthor={Cosmin Bararu}}
\input{shared}

\ifhtmlmode
\definecolor{slate}{HTML}{64748B}
\newenvironment{cols}{}{}
\newcommand{\columnbreak}{\par}
\newcommand{\secname}[1]{\section{#1}}
\newcommand{\Spread}[2]{\section{#2}}
\newcommand{\minihead}[1]{\subsection*{#1}}
\newcommand{\WideHere}[3]{\begin{figure}[htbp]\centering #2\caption{#3}\label{#1}\end{figure}}
\newcommand{\Wide}[3]{\begin{figure}[htbp]\centering #2\caption{#3}\label{#1}\end{figure}}
\newcommand{\Data}[3]{\begin{table}[htbp]\centering #2\caption{#3}\label{#1}\end{table}}
\newcommand{\Panel}[2]{\begin{quote}\noindent\textbf{#1.}\par\smallskip #2\end{quote}}
\newcommand{\pill}[3]{\item \textbf{#1\enspace #2:} #3}
\renewcommand{\room}[1]{}
\renewcommand{\best}[1]{\textbf{#1}}

\title{PrefixSplat: Shared Level of Detail for Multi-Camera Gaussian Splatting}
\author{Cosmin Bararu}
\date{December 2026}
\else
\newenvironment{cols}{\begin{multicols}{2}\raggedcolumns\noindent\ignorespaces}{\end{multicols}}
\newcommand{\secname}[1]{{\par\noindent\sffamily\bfseries\fontsize{17}{20}\selectfont\color{ink}{\color{blue}\thesection}\enspace #1\par}}
\newcommand{\Spread}[2]{\room{.14\textheight}\addvspace{16pt}\markboth{#1}{}\refstepcounter{section}\pdfbookmark[1]{#2}{sp\thesection}\secname{#2}\vspace{5pt}}
\newcommand{\minihead}[1]{\par\addvspace{6pt}{\noindent\sffamily\bfseries\color{ink}#1\par}\nobreak\noindent\ignorespaces}
\newcommand{\WideHere}[3]{\par\addvspace{6pt}\noindent\begin{minipage}{\linewidth}\centering #2\par\captionof{figure}{#3}\label{#1}\end{minipage}\par\addvspace{8pt}}
\newcommand{\Wide}[3]{\begin{figure}[!htbp]\centering #2\par\caption{#3}\label{#1}\end{figure}}
\newcommand{\Data}[3]{\begin{table}[!htbp]\centering\small\sffamily\renewcommand{\arraystretch}{1.21}#2\par\caption{#3}\label{#1}\end{table}}
\newcommand{\Panel}[2]{\par\addvspace{6pt}\noindent\begingroup\setlength\fboxsep{0pt}\colorbox{paper}{\color{blue}\vrule width 2.1pt\hspace{10pt}\begin{minipage}{\dimexpr\linewidth-22.1pt}\color{ink}\vspace{8pt}{\sffamily\bfseries\small\color{blue}#1\par}\vspace{2pt}\noindent #2\par\vspace{8pt}\end{minipage}\hspace{10pt}}\endgroup\par\addvspace{9pt}}
\newcommand{\pill}[3]{\begin{minipage}[t]{.313\linewidth}\sffamily\small{\bfseries\color{blue}#1\enspace #2}\par\vspace{1pt}{\color{slate}#3}\end{minipage}}
\fi

\begin{document}
\ifhtmlmode
\maketitle
\begin{abstract}
\input{abstract}
\end{abstract}
\begin{itemize}
\pill{01}{Order}{Order the originals once in each block.}
\pill{02}{Represent}{Fit eight splats to cover distant surfaces.}
\pill{03}{Select}{Let each camera choose where to stop.}
\end{itemize}
\WideHere{headlight}{\art{.92}{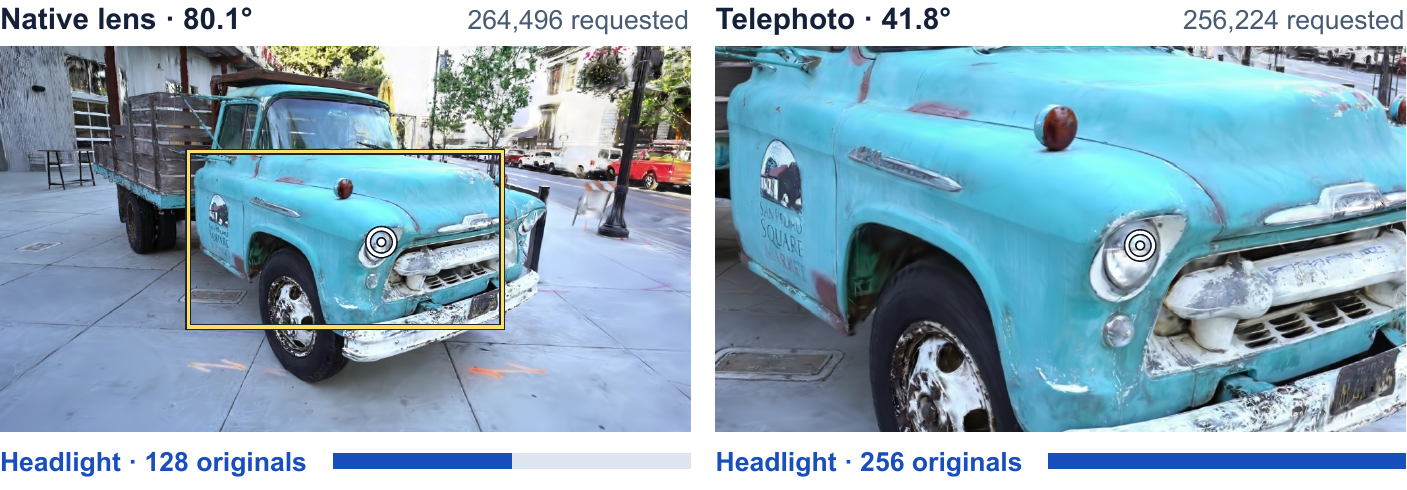}}{\lenscap}
\section{Introduction}
\else
\color{ink}
\thispagestyle{empty}
\noindent{\color{blue}\rule{.24\linewidth}{2.3pt}}{\color{blue!18}\rule{.76\linewidth}{.5pt}}\par\vspace{5pt}
\noindent{\sffamily\footnotesize\color{slate}{\bfseries\color{blue} RESEARCH PREPRINT}\quad / \quad 3D GAUSSIAN SPLATTING\hfill DECEMBER 2026}\par\vspace{4pt}
\noindent{\sffamily\bfseries\fontsize{20.5}{23.7}\selectfont PrefixSplat: Shared Level of Detail for\\Multi-Camera Gaussian Splatting\par}\vspace{5pt}
\noindent{\sffamily\bfseries Cosmin Bararu}\par\vspace{10pt}
\noindent\pill{01}{Order}{Order the originals once in each block.}\hfill
\pill{02}{Represent}{Fit eight splats to cover distant surfaces.}\hfill
\pill{03}{Select}{Let each camera choose where to stop.}
\par\vspace{6pt}{\color{blue!20}\hrule}\vspace{5pt}
\WideHere{headlight}{\art{.92}{headlight}}{\lenscap}
\Panel{ABSTRACT}{\setlength{\parindent}{0pt}\setlength{\parskip}{3.5pt}\input{abstract}}
\clearpage
\refstepcounter{section}\pdfbookmark[1]{Introduction}{opening}
\noindent{\sffamily\bfseries\large{\color{blue}1}\enspace Introduction}\par
\fi
\input{body}
\ifhtmlmode
\newcommand{\doi}[1]{\href{https://doi.org/#1}{\nolinkurl{doi:#1}}}
\newcommand{\showeprint}[2][]{\href{https://arxiv.org/abs/#2}{arXiv:#2}}
\newcommand{\showURL}[1]{#1}
\bibliographystyle{ACM-Reference-Format}\bibliography{references}
\else
\room{.14\textheight}\addvspace{16pt}\markboth{References}{}\pdfbookmark[1]{References}{bib}
\begingroup\small\setlength{\bibsep}{4.6pt}
\newcommand{\doi}[1]{\href{https://doi.org/#1}{\nolinkurl{doi:#1}}}
\newcommand{\showeprint}[2][]{\href{https://arxiv.org/abs/#2}{arXiv:#2}}
\newcommand{\showURL}[1]{#1}
\bibliographystyle{ACM-Reference-Format}\bibliography{references}
\endgroup
\fi
\end{document}

%% file: shared.tex
\newcommand{\room}[1]{\par\penalty-100\begingroup\dimen0=#1\relax\dimen2=\pagegoal\advance\dimen2-\pagetotal
  \ifdim\dimen0>\dimen2 \ifdim\dimen2>0pt \vfil\fi\break\fi\endgroup}
\newcommand{\art}[2]{\includegraphics[width=#1\linewidth]{figures/#2.pdf}}
\newcommand{\prefixcap}{Illustrative requests of 32, 96 and 256 splats share one list of 256 originals. The renderer stores the eight fitted splats separately.}
\newcommand{\lenscap}{Truck from one position. The box marks the telephoto view. At the headlight, the native lens reads 128 originals and the telephoto reads all 256 from the same block.}
\newcommand{\FirstUpgrade}{N_{\mathrm{up}}}
\newcommand{\Nc}{N_{\mathrm{cross}}}
\newcommand{\norm}[1]{\lVert#1\rVert}
\newcommand{\best}[1]{{\color{blue}\bfseries #1}}
\newcommand{\tabwide}[2]{\begin{tabular*}{\linewidth}{@{\extracolsep{\fill}}#1@{}}\toprule #2\bottomrule\end{tabular*}}

%% file: abstract.tex
PrefixSplat is a training-free level-of-detail algorithm for 3D Gaussian splatting. Its goal is to preserve more visible detail at the same rendering budget, using a single scene shared by many cameras, as in autonomous vehicles and drones.

Sensor simulation for driving, aerial autonomy, and robotics renders city-scale scenes through wide-angle and telephoto cameras at the same time. Many level-of-detail methods retrain each scene, store separate levels, or apply one scene-wide cutoff. PrefixSplat orders the original splats once per spatial block. Every camera reads from the start of a block and stops where it needs, so the longest request contains all shorter ones.

In four-camera tests, PrefixSplat lowered mean perceptual error relative to block-matched PRoGS in all nine combinations of three scenes and three lens groups at equal per-block counts. Sharing one range needed 25.7--29.8\% fewer distinct original records than separate per-level copies. Across eight public scenes (57.2M splats), replacing eight fitted coarse splats with sixteen originals raised near-view error by 53--156\%; a four-byte lower-convex-hull summary per block guides when upgrading pays off.

In offline tests at an equal tile limit, its color-and-coverage rule had lower mean error than screen density, discrete levels, and offline error curves in all 35 eligible conditions. Against screen density, the average reduction was 25.9\% on standard scenes and 12.8\% on cities. On one NVIDIA L40S at native resolution, one lightweight visibility pass lowered foreground error in all six multi-camera rigs against screen-density selection at matched GPU time (10.1\% on average). Eleven synchronized native 4K cameras (91.2M pixels per step) ran at a median 51--52 FPS from one shared scene.

%% file: body.tex
\begin{cols}
In Figure~1, the native camera asks for 264,496 splat records and the telephoto asks for 256,224. They share 158,440 of those records, so one pool of 362,280 distinct originals serves both views.

This sharing property breaks the scaling bottleneck of physical AI simulation. Autonomous vehicles, drones, and robots operate synchronized rigs of 6--12+ heterogeneous cameras---pairing wide surround fisheyes with long-range telephotos resolving hazards hundreds of meters ahead. Methods that retrain a hierarchy for each scene are costly across many scenes, while storing detail separately for each lens uses extra GPU memory.

A Gaussian splat projects onto the screen as a soft ellipse~\cite{kerbl20233dgs}. PrefixSplat divides an existing scene into spatial blocks and orders the originals once in place so opening slots cover visible surfaces. Each camera reads a contiguous \emph{prefix} from slot zero and stops independently---letting a telephoto pull 256-splat fidelity on distant hazards while wide cameras hold coarse prefixes with zero drift (Dual-Pin), scaling massive environments on a single GPU.
\end{cols}
\ifanon
\Panel{What the shared order buys}{One list per block lets each lens stop independently. We prove the minimum shared range; ordering is empirical and cut Far-25\% FLIP by 11.7\% vs.\ block PRoGS across five scenes.}
\else
\Panel{Two decisions shape the image}{\textbf{Which detail comes first?} At a quarter of the originals per block, PrefixSplat reduced mean perceptual error in distant views by 11.7\% against block-matched PRoGS across five scenes.\par\smallskip
\textbf{When is more detail worth its cost?} A fitted surface can outperform a longer list of originals. Even an accurate visibility estimate can leave too little time to draw what the camera sees. At an equal tile limit, our color and coverage rule had lower mean error than screen density, discrete levels, and offline curves in \textbf{all 35 eligible conditions}.}
\input{requests}
\fi

\ifanon
\Wide{pipeline}{\art{.96}{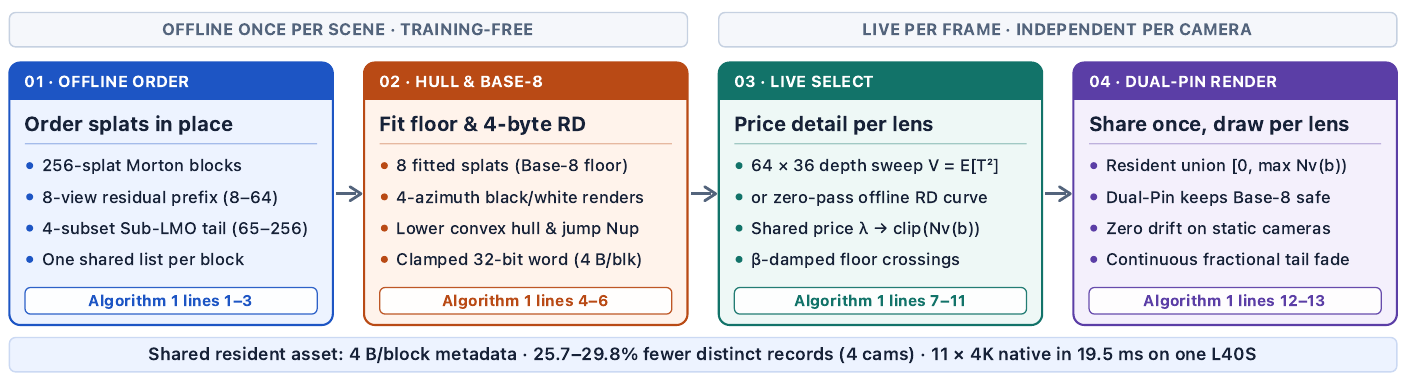}}{Four-stage PrefixSplat architecture color-matched to Algorithm~1: offline in-place ordering (cobalt), 4-byte hull and Base-8 floor (terracotta), live per-camera selection (teal), and Dual-Pin shared rendering (plum).}
\input{alg-prefixsplat}
\section{Related work}\else\ifhtmlmode\section{Related work}\else\vspace{4pt}\markboth{Prior work}{}\refstepcounter{section}\pdfbookmark[1]{Related work}{sp\thesection}\secname{Related work}\vspace{4pt}\fi\fi
\begin{cols}
\input{related}
\end{cols}
\ifanon

\else
\Wide{pipeline}{\art{.98}{pipeline}}{Four-stage PrefixSplat architecture color-matched to Algorithm~1: offline in-place ordering (cobalt), 4-byte lower-convex-hull and Base-8 floor (terracotta), live per-camera selection (teal), and Dual-Pin shared rendering (plum).}
\input{alg-prefixsplat}
\Spread{Ordering}{Which splats belong at the front?}\label{sec:ordering}
\fi
\ifanon
\Wide{lodplate}{\art{.98}{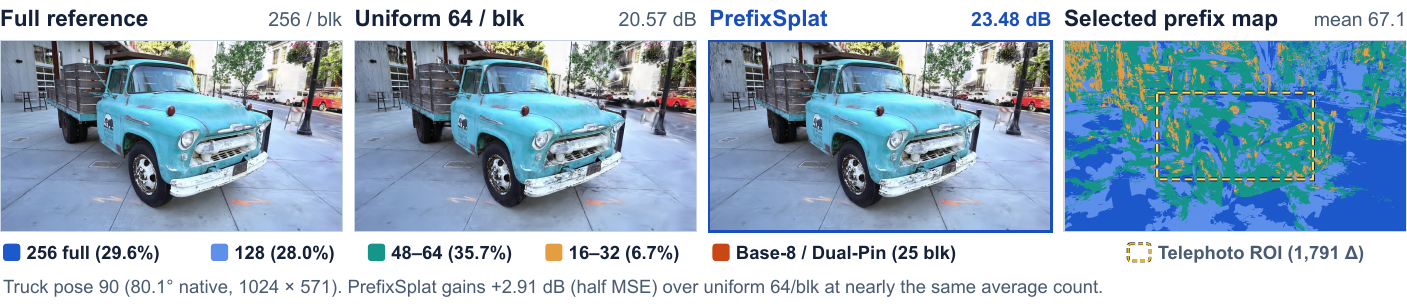}}{Truck pose 90 (80.1$^\circ$ native, $1024\times 571$). PrefixSplat gains $+2.91$\,dB (half MSE) over uniform 64 originals per block at nearly the same average count (67.1/blk). Right: exact per-pixel selected prefix tier with telephoto ROI ($1,791/2,013$ shared blocks differ across lenses; 25 Dual-Pin conflicts).}
\else
\Wide{garden}{\art{.98}{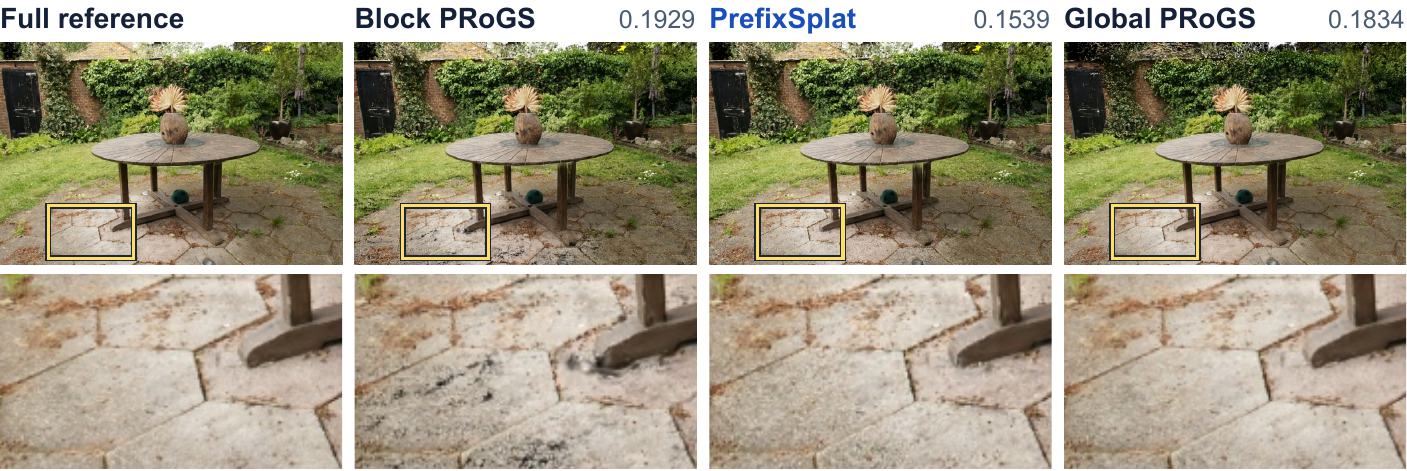}}{Garden at 25\% of the originals. Look at the paving by the table leg. In this view PrefixSplat reduces whole-image FLIP by 20.3\% against block PRoGS. Lower scores are closer to the full render.}
\fi
\ifanon\section{Which splats belong at the front?}\fi
\begin{cols}
\minihead{Fill the gaps}
A row of nearly identical splats on a bright wheel rim can score highly in a full render, yet placing all of them near the front leaves the spokes missing. We permute originals in place within each spatial block by rendering eight reference views and extending the opening quarter in progressive rounds—stopping at 8, 16, 24, 32, 48, and 64 records for a 256-splat Morton block—while re-rendering the partial prefix between rounds.

Let $C$ and $T$ denote partial premultiplied color and remaining transmittance. Rather than re-sorting every pixel per candidate, a single front-or-back depth test places a candidate of opacity $a$ and color $c$ in front or behind, giving
\[
 \widetilde C_{\rm front}=ac+(1-a)C,\quad
 \widetilde C_{\rm back}=C+Tac .
\]
Given reference color $F$, opacity $A$, and sampling stride $s$, we sum the score below over accepted pixels and views,
\[
 g=s^2\left[aTA+1.5\max(0,\delta)\right],\qquad
 \delta=\norm{F-C}_1-\norm{F-\widetilde C}_1 ,
\]
so early slots prioritize closing uncovered gaps while pulling partial pixel colors closer to the full reference.

\minihead{Reconsider hidden records}
For the remaining three quarters, we split unselected candidates into four disjoint random subsets, render each subset alone, and rank splats by accumulated opacity times preceding transmittance. Because neighbors in other subsets can no longer occlude a candidate, this one-round tail score (Sub-LMO, inspired by leave-many-out pruning~\cite{jeong2026lmnop}) exposes hidden detail cleanly.
\end{cols}
\Data{order}{\tabwide{lrrrrrr}{Order & Far 12.5\% & Far 25\% & Far 50\% & Far 75\% & Near 25\% & Near 75\%\\\midrule
PRoGS per block & 0.1884&0.1118&0.0468&\best{0.0165}&0.1733&0.0208\\
Subset only & 0.1999&0.1288&0.0570&0.0172&0.1517&\best{0.0164}\\
Residual only & \best{0.1645}&\best{0.0987}&\best{0.0457}&0.0166&\best{0.1503}&0.0227\\
PrefixSplat, 256&\best{0.1645}&\best{0.0987}&0.0508&0.0179&\best{0.1503}&\best{0.0164}\\\midrule
PrefixSplat, KD leaves of 1,024&0.1680&0.1009&0.0491&0.0147&0.1514&0.0133\\
PRoGS octree &0.1766&0.0958&0.0307&0.0069&0.1479&0.0096\\
PRoGS global &0.1478&0.0721&0.0183&0.0050&0.1164&0.0065\\}}{Mean FLIP~\cite{andersson2020flip} against the full render (lower is better) across eight held-out views each on Truck, Train, Bicycle, Garden, and Counter~\cite{knapitsch2017,barron2022}. Blue marks the lowest error within the matched 256-splat block group (top four rows); rows below the rule alter block size, spatial constraints, or scoring view count.}
\begin{cols}
With the same blocks, scoring views and per-block counts, PrefixSplat reduces mean FLIP in all five scenes at Far 25\% (0.1118 to 0.0987 overall). The first quarter uses residual ordering alone. The randomized tail helps at Near 75\% but increases error at Far 50\% and 75\% relative to block PRoGS. Global PRoGS reaches 0.0721 at Far 25\% using more scoring views and a single scene-wide cutoff. That cutoff cannot extend just one block for a second lens.
\end{cols}

\Spread{Representation}{When sixteen originals lose to eight fitted splats}
\begin{cols}
A generous prefix holds fine detail, whereas the first eight originals often leave holes because their footprints cover too little area. To solve this distant coverage wall, we fit eight coarse Gaussians per dense block via six rounds of optical-mass-weighted k-means++ clustering, preserving second moments and deriving opacity from optical mass. Stored separately as \emph{Base-8}, this floor adds 3.125\% to a full 256-splat block. Upgrading to sixteen originals replaces that fitted surface with unmerged primitives—a swap that can worsen the image sharply.

We rendered each full scene across ten prefix settings, kept pixels with reference opacity above 0.5, and assigned each pixel to its full-render owner block (excluding observations under four pixels) so dividing summed squared error by retained pixel count weights blocks by screen footprint.
\end{cols}
\Wide{hulls}{\art{1}{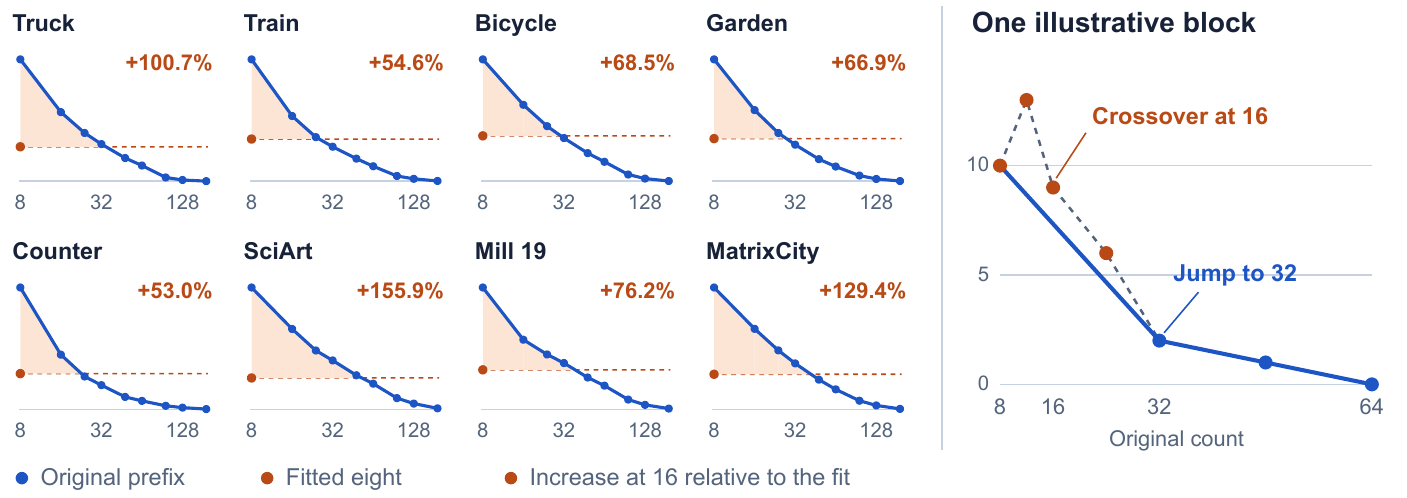}}{Left, Near views of eight public scenes. Each plot has its own vertical scale. Percentages compare the pixel-weighted mean squared error (MSE) at native sixteen with fitted eight. Right, illustrative errors separate the first improvement from the best improvement per added record.}
\begin{cols}
\minihead{A dip in quality}
Stepping from fitted eight to native sixteen raises scene-wide Near MSE by 53.0\% on Counter and up to 155.9\% on SciArt, with 41.5\% to 75.8\% of observations worsening beyond 5\% plus $10^{-5}$ (and large foreground blocks shifting the mean). Even among originals, adding a translucent splat can tint a pixel or hide another layer: 10.0\% to 42.2\% of Near observations show at least one upward step, compounded as neighboring layers change together.

\minihead{Two ways to leave the floor}
Let $E_F$ be the error of Base-8 and $E(k)$ the sampled error at native count $k$. The crossover $\Nc$ is the smallest sampled native count strictly beating $E_F$ (native eight may compete at equal cost; positive fitted error defaults to 256 if no earlier sample wins; zero fitted error omits $\Nc$). Choosing an upgrade instead selects the steepest positive error drop per added record:
\[
 \FirstUpgrade\in\underset{k>8}{\arg\max}\ \frac{E_F-E(k)}{k-8}.
\]
We evaluate sampled lengths only, keep the farthest tied endpoint for a positive maximum, and stay on the floor when none exists. Fitted-eight and native-eight runs keep separate curves: in fitted-floor mode, native eight joins the $\Nc$ diagnostic while $\FirstUpgrade$ scans $k>8$ from Base-8.
\end{cols}
\Panel{Proposition 1\enspace / \enspace The price of an upgrade}{For a fixed additive error model with linear price $\lambda$, a point strictly above the lower convex hull cannot minimize $E(k)+\lambda k$, whereas points lying on a hull edge may tie.}
\begin{cols}
\minihead{Proof}
At any interior count strictly above a hull chord, linearly interpolating the two hull endpoints to the same count keeps the price term identical while yielding strictly lower error, so at least one endpoint must beat the interior point. Summing these per-block inequalities establishes optimality for the additive model at whatever budget $\lambda\geq0$ attains~\cite{everett1963,shoham1988}.

\minihead{Where the proof stops}
In Fig.~\ref{hulls}, sixteen saves one unit for eight added records while thirty-two saves eight for 24, yet a hard integer cap of sixteen makes thirty-two infeasible and leaves sixteen optimal despite lying above the hull. Moving to a fitted parametric curve, an arbitrary integer budget, or a novel viewpoint therefore requires separate empirical verification.
\end{cols}

\Spread{Compositing}{How much of an error reaches the camera?}
\begin{cols}
Take an opaque gray surface at linear intensity 0.20 and halve its opacity while keeping its intrinsic color. Against a matching gray backdrop the pixel stays at 0.20, whereas against white sky it jumps to 0.60 from the exact same loss of coverage.

A block evaluated in isolation cannot know what surface lies behind it, nor whether a wall or thin foliage sits in front—both depend strictly on the live camera rendering the frame.
\end{cols}
\Wide{layers}{\art{.98}{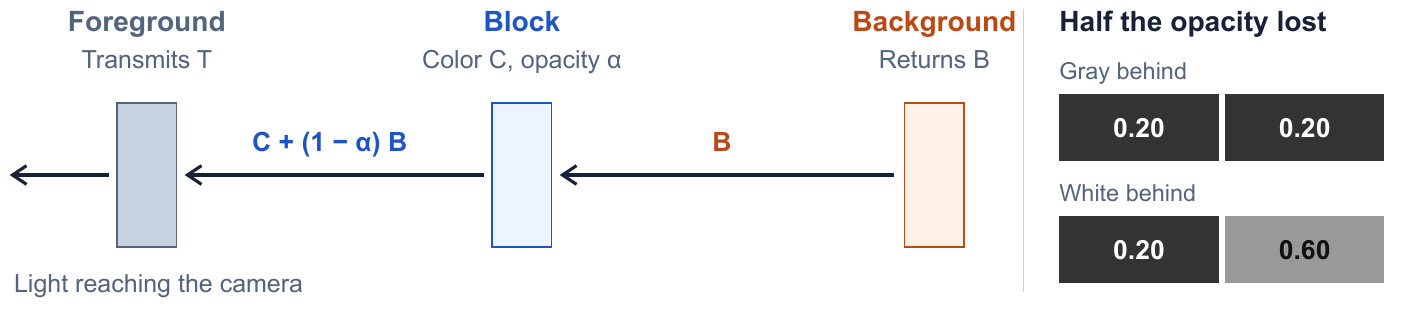}}{The foreground attenuates a change in the middle layer. The background determines the color exposed by a gap. The swatches show linear scalar values in an illustrative pixel.}
\Panel{Proposition 2\enspace / \enspace A fixed foreground and background}{Let $F$ denote foreground premultiplied color and $T$ the fraction of light it transmits, while a contiguous middle layer contributes premultiplied color $C$ and opacity $\alpha$ in front of background color $B$. For any perturbation confined to that layer,
\[
\begin{aligned}
 I&=F+T\big(C+(1-\alpha)B\big),\\
 \Delta I&=T(\Delta C-B\Delta\alpha),\\
 \norm{\Delta I}^2&=T^2\norm{\Delta C-B\Delta\alpha}^2 .\end{aligned}
\]
The second expression follows by subtraction and the third by taking the squared norm.}
\begin{cols}
\minihead{An exact identity for one layer}
A foreground transmitting half the light halves the radiance change and quarters squared error, while measuring an isolated block over black ($B=0$) drops the background term completely and misses pure opacity holes whenever premultiplied color stays fixed.

Because color and opacity changes can partially cancel, separating them into independent squared terms gives an upper bound,
\[
 \norm{\Delta I}^2\leq
 2T^2\big(\norm{\Delta C}^2+\norm{B}^2(\Delta\alpha)^2\big).
\]
In a full frame, splats from different blocks also interleave in depth and change simultaneously, so this identity motivates a per-block priority weight rather than making frame error strictly additive across blocks.

\minihead{Two sweeps for a live camera}
At runtime, each camera projects candidate blocks onto a coarse $64\times36$ grid grouped into 256 logarithmic depth buckets. A front-to-back sweep accumulates $V$, the mean of $T^2$ over the cells each block spans, while a reverse sweep estimates the background color $B$ behind it.

Averaging $T^2$ differs importantly from squaring the average transmittance: when half of a block's cells are clear and half are opaque, $\mathbb{E}[T^2]$ is 0.50 versus 0.25 for $(\mathbb{E}[T])^2$, preserving a stronger signal from unoccluded cells.

Whenever remaining transmittance $T(1-\alpha)$ is strictly positive, the final pixel also yields $B$ algebraically in one pass,
\[
 B=\frac{I-F-TC}{T(1-\alpha)},
\]
though our measured two-sweep CPU implementation retains the reverse pass to avoid amplifying noise through small denominators.

\minihead{Visibility and occlusion}
Whereas a conservative depth test can hard-cull fully hidden work when its lens-projected bounds hold, this coarse grid estimates where detail is worth spending on surviving blocks. Because a thin wire or narrow gap may occupy only part of a cell, a low visibility score alone never justifies discarding the coarse floor.
\end{cols}

\Spread{Allocation}{What the package can tell an unseen camera}
\begin{cols}
\minihead{A curve from four directions}
Offline, we render each block in isolation from four azimuths at $5^\circ$ elevation on a $24\times24$ grid, choosing the first upgrade from errors averaged over black and white backgrounds. To fit the smooth tail, we sum squared color residual over the mean block color plus one quarter of squared transmittance error, recording the second term's share across samples as the coverage fraction $f$.

For block size $n$ and prefix count $k$, we model remaining distortion as
\[
 \widehat E(k)=A\,G_p(k,n),\quad
 G_p(k,n)=\int_k^n x^{-p}\,dx ,
\]
whose marginal value decays as $A k^{-p}$, with $A$ setting overall scale and $p$ setting how rapidly returns diminish. For each trial exponent we fit the intercept across up to sixteen positive nonterminal hull samples, clamping it \emph{inside} each of the 64 grid trials in the fixed format,
\[
 m_p=\operatorname{clip}_{[-12,3.75]}\!
 \left(\frac{1}{J}\sum_{j=1}^J
 \log_2\frac{E_j}{G_p(k_j,n)}\right),
\]
and quantizing the intercept that minimizes squared log residuals so every chosen slope pairs with a representable amplitude.

\minihead{Value per tile}
At runtime, each camera projects a tight core radius, clips it to the viewport to obtain visible area $S$, and computes background contrast $h=\norm{B-\mu}^2/3$ against the block's mean color $\mu$. Our color and coverage rule weights each block by
\[
 W=S V A\big[(1-f)+(0.05+4h)f\big].
\]
To price rasterization fanout across 16-pixel tiles from mean projected splat radius $r$ in pixels, we estimate per-splat cost as
\[
 c=1+0.35\big[(1+2.5r/16)^2-1\big].
\]
A shared Lagrange price $\lambda$ yields a provisional count $(W/(\lambda c))^{1/p}$, which we adjust toward the frame budget and clamp to the valid range. Inside the first jump, comparing $\lambda$ against the chord's average gain per cost selects cleanly between Base-8 and the upgrade vertex, while above it the trailing fractional splat fades in smoothly.

In practice, the implementation floors $V$ at 0.0002 and $SV/c$ at $10^{-8}$. Those numerical floors, empirical contrast coefficients, and tile-cost terms sit outside the exact price argument and can misprice very thin objects near a lens border.
\end{cols}
\Data{formats}{\tabwide{llp{.53\linewidth}}{Experiment & Exponents & Four-byte representation\\\midrule
Offline allocation & 0.75--3.50 & One byte each for amplitude, slope, core and jump.\\
Live comparisons & 0.50--2.50 & Scene-scaled amplitude. Color and coverage uses 7, 5, 6, 7 and 7 bits. Visibility alone stores amplitude, exponent, radius and jump in one byte each.\\
Fixed fit (canonical) & 0.25--2.50 & Same five field widths. Shared log amplitude range across scenes; canonical format used for fit, probe, motion, build, and L40S CUDA studies.\\}}{Three decoders share a size. The 36-condition comparison and transformed cameras use the experimental live decoder; the fixed fit is the canonical cross-scene format used in the production CUDA benchmarks.}
\begin{cols}
\minihead{What fits in the word}
From least-significant bits upward, the fixed 32-bit word packs log amplitude (step 0.125, code zero holding the floor), coverage fraction, exponent, square root of the core-to-bound radius ratio, and half the upgrade jump rounded up (code zero disabling skipping, 127 requesting the full block).

\minihead{What the word misses}
Across 222,296 eligible blocks, only 105 hit the lower amplitude bound; clamping inside the exponent search updates 65 exponents and cuts median log fit error on those 105 blocks from 1.2996 to 0.1844 (against an overall median of 2.771). While the fit is too coarse to forecast absolute pixel error, it ranks upgrade priorities accurately—shifting eight-scene mean FLIP at a target of 64 by roughly one millionth.
\end{cols}
\Panel{Working storage}{Only the four-byte word travels on disk with the asset. At load time, visibility-only allocation derives four additional working bytes per block for optical cross-section, whereas color and coverage adds twenty bytes for cross-section, mean RGB color, and radius (separate from bounds, coarse grids, history, and sorting buffers).}

\Spread{Image quality}{Which blocks should receive more detail?}
\begin{cols}
\minihead{Hold the order fixed}
Our primary baseline is screen density, which assigns prefixes smoothly from projected detail with a fractional tail. Holding block order fixed, we compare it against adding the first upgrade, a six-level discrete allocator, an offline error curve, two live visibility weights, and full color and coverage alongside uniform per-block counts.

A target of 64 splats per full block sets the overall budget scale while letting blocks trade detail across the frame. Because one tile entry pairs one projected splat with one touched tile, each view sets its cap to the smaller tile count of uniform selection and screen density (either baseline may individually exceed that cap), and our offline evaluator searches for each candidate setting under the measured limit.
\end{cols}
\Data{allocation}{\tabwide{lrrrrrr}{&\multicolumn{3}{c}{Five standard scenes}&\multicolumn{3}{c}{Three cities}\\\cmidrule(lr){2-4}\cmidrule(lr){5-7}
Rule & FLIP $\downarrow$ & dB $\uparrow$ & Tiles / limit & FLIP $\downarrow$ & dB $\uparrow$ & Tiles / limit\\\midrule
Uniform&0.14048&25.42&1.012&0.17239&23.71&1.025\\
Screen density&0.13541&24.61&1.000&0.18210&22.48&1.000\\
Screen density + first upgrade&0.13275&24.91&1.000&0.17328&22.89&1.000\\
Six discrete levels&0.16593&22.58&1.000&0.17839&22.82&0.999\\
Offline curve&0.12413&26.65&1.000&0.16561&23.98&1.000\\
Linear visibility&0.11219&27.25&1.000&0.14266&25.66&0.999\\
Squared visibility&0.10782&27.42&1.000&0.14190&25.56&1.000\\
\best{Color and coverage}&\best{0.10578}&27.86&1.000&\best{0.13830}&25.97&0.998\\}}{Near views, fitted eight, target of 64 per full block. Each scene has equal weight. Standard scenes use eight views at 640 pixels wide. Cities use twelve at 400. Peak signal-to-noise ratio (PSNR) rises as squared error falls. Tile ratios are means rounded to three decimals.}
\ifanon\else
\Wide{lodplate}{\art{.98}{lod-plate}}{Truck pose 90 (80.1$^\circ$ native, $1024\times 571$). Left to right: full reference (256/blk), uniform 64/blk ($20.57$\,dB), adaptive PrefixSplat ($23.48$\,dB, $+2.91$\,dB / half MSE at mean 67.1/blk), and exact per-pixel selected prefix tier with the dashed telephoto ROI ($1,791/2,013$ shared blocks extend further along the same list; 25 Dual-Pin conflicts).}
\fi
\Wide{results}{\art{1}{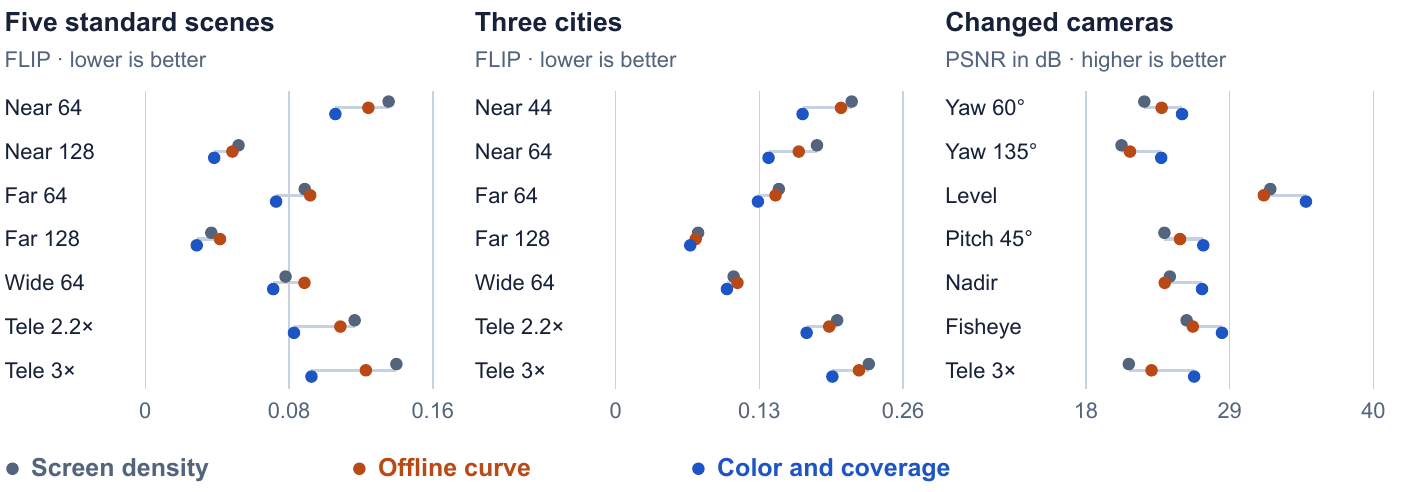}}{Selected comparisons with the fitted floor. Left and center show FLIP at the indicated targets. Telephoto uses 64. Right, mean PSNR across eight anchors on two scenes, also at 64. The transformed-camera test uses the screen density tile limit.}
\begin{cols}
\minihead{How often the result holds}
Color and coverage improves mean FLIP over screen density, discrete levels, and offline curves in \textbf{all 14 standard and all 21 eligible city conditions} within the tile limit. Against screen density, the average reduction is $25.9\%$ on standard scenes and $12.8\%$ on cities. Uniform counts reach lower error in seven city conditions, where they exceed that limit by $10\%$ to $66\%$ on average. Color and coverage also beats offline curves on city PSNR in 18 of 21 (with all three losses at a target of 128).

One additional close SciArt view at a target of 20 with Base-8 reaches $1.2416$ times the tile limit; we exclude that entire condition from the 35 within-limit counts above while retaining all 36 in the supplement.

\minihead{Is the second sweep worth it?}
Squared visibility alone already captures most of the improvement in Table~\ref{allocation}, while full color and coverage improves FLIP further in eight of fourteen standard settings and all 21 eligible city settings. Because the full arm also updates the fitted curve and tile estimate, this comparison cannot isolate background color in isolation or establish an end-to-end GPU frame-time win.
\end{cols}

\Spread{Camera changes}{Protecting detail at the edge of a lens}
\begin{cols}
A wide-angle lens can sit inside a block's conservative culling sphere while the smaller core used for allocation projects completely outside the viewport. The culler rightly retains the block, yet an unguarded core-weighted allocator can score its visible outer strip as nearly worthless—allowing one near-field strip to dominate frame error.

\minihead{A proposed local safeguard}
To handle that mismatch without extra rendering passes, we check the current projection for disagreement between the conservative bound and clipped core: whenever the bound encloses the camera and the projected core covers at most one pixel, we retain the screen-density request (with its first upgrade) for that block and reprice remaining upgrades from the residual budget, reporting any shortfall if the protected set alone exceeds the limit.

Because this check uses only quantities already computed before drawing, it requires no extra image pass; however, if a renderer already assigns priority from a visible outer-box floor, reserving additional splats here can unnecessarily take budget away from in-frame blocks. All benchmarks below run the original allocator, without this safeguard.
\end{cols}
\Wide{edge}{\art{.87}{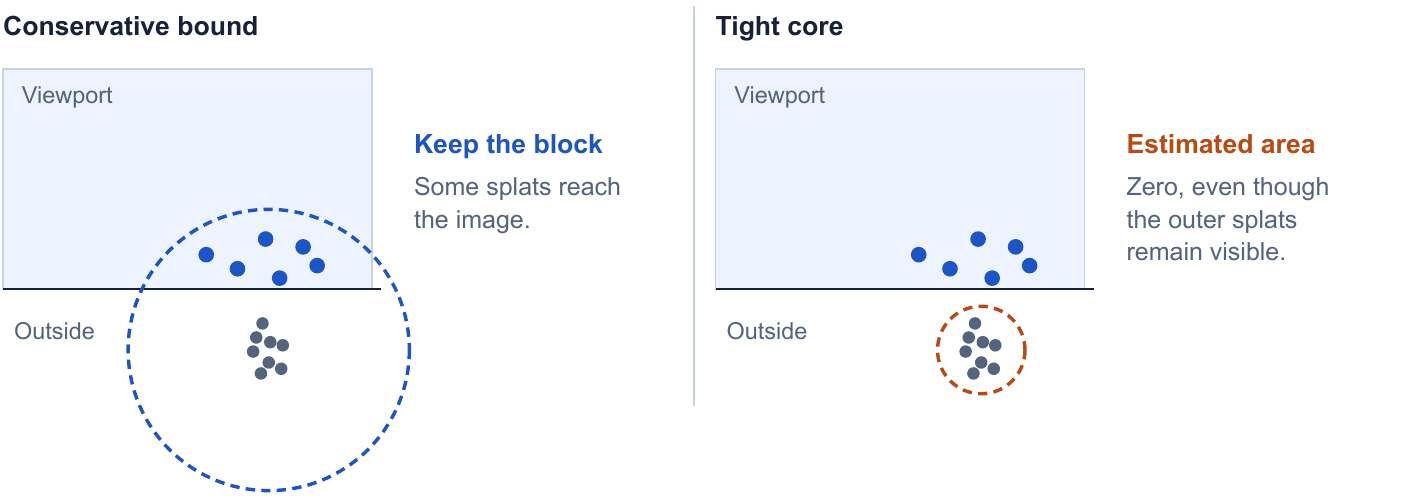}}{Illustrative projection. The conservative bound intersects the image while the dense core misses it. Blue points are visible in both panels. Replacing the conservative visibility test with the core would lose the entire block.}
\begin{cols}
\minihead{Change the camera after packaging}
Holding the asset frozen, we perturb yaw, pitch, or focal length one property at a time across four Truck and four SciArt anchor poses (10 transformations per anchor, yielding 80 views at 480 px wide on Truck and 400 px on SciArt, with unchanged $0^\circ$/$1\times$ controls counted separately).

At a target of 64 with Base-8 under screen density's tile limit, color and coverage improves MSE in 77 of 80 transformed views and FLIP in 68 (beating offline curves in 77 and 76). Note that these perturbations share eight anchor poses across two reconstructions and estimate scene up from available camera rotations, including held-out orientations.

\minihead{When the metrics disagree}
On Truck, the $140^\circ$ fisheye and $0.55\times$ wide views gain 2.64 dB and 3.95 dB PSNR respectively, yet FLIP edges slightly upward ($0.06317\to0.06393$ and $0.07547\to0.07731$), whereas the $3\times$ telephoto view improves on both—illustrating that lower squared color error can coexist with slightly softer visible texture.

\minihead{When redistribution hurts}
In a separate three-city donor experiment, letting donors drop to Base-8 lowers mean FLIP against uniform by 15.0\% at a target of 20 and 14.0\% at 44, but raises FLIP by 59.5\% at 128—whereas keeping donors on bounded native prefixes cuts FLIP by 9.7\% instead, because surrendering generous native prefixes to fund other blocks is too costly.
\end{cols}
\Panel{Two kinds of missing detail}{A tighter geometric core can miss visible outer splats, yet even an exact bound cannot restore a thin or tiny high-contrast cue omitted from a short prefix: in a synthetic two-cable stress test at 16 splats per block, contrast-based promotion dropped one cable completely, confirming that projected area and mean contrast alone do not preserve connectivity. Similarly, tiny bright signals with minimal 3D area (such as distant traffic-light bulbs or thin signage) can dim under area-weighted truncation; weighting offline prefix order by capped local color contrast or pinning safety-critical semantic blocks to full prefix ($N_v(b)=256$) in the live selector resolves this without changing the shared-prefix format.}

\Spread{Aerial scenes}{Choosing an order without a flight plan}
\begin{cols}
While a simple camera ring surrounds a parked truck cleanly, the same ring around a city can clip through buildings or leave interior streets unseen. We therefore tested synthesizing ordering views purely from reconstructed geometry on real captures (SciArt and Mill 19) and synthetic urban data (MatrixCity)~\cite{lin2022urbanscene,turki2022meganerf,li2023matrixcity}.

We identify the vertical axis from the smallest 3rd-to-97th percentile span, split the horizontal footprint into a $3\times3$ grid, and run a six-neighbor flood fill on a $24^3$ voxel grid per tile to locate open space. After proposing eight cameras per tile and scoring $120\times90$ previews, we greedily choose sixteen views maximizing novel block and viewing-octant coverage.
\end{cols}
\Wide{city}{\art{.94}{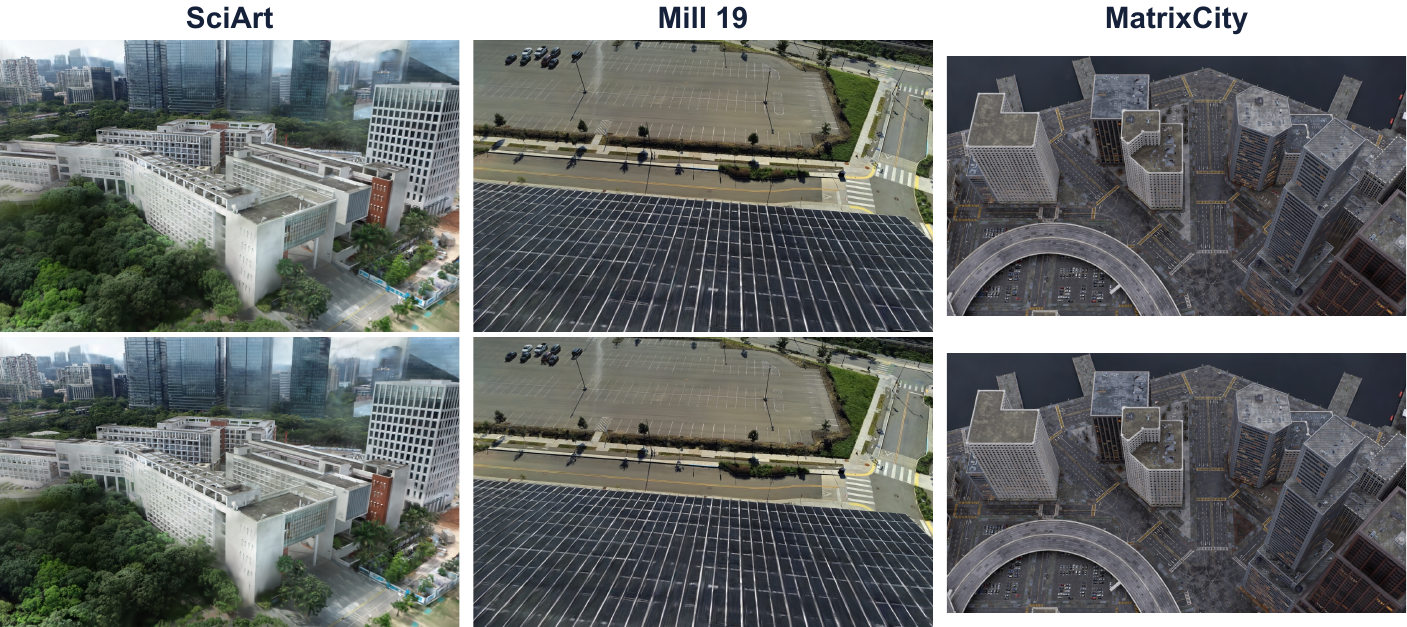}}{Full reconstruction above, PrefixSplat below. Each reduced view uses 128 originals per complete block and an order built from synthetic cameras. These crops come from 1,200-pixel-wide renders.}
\Data{aerial}{\tabwide{lrr}{Ordering strategy & 64 originals & 128 originals\\\midrule
PRoGS control &0.1681&0.0781\\
PrefixSplat with known cameras &0.1751&0.0795\\
PrefixSplat with tiled scoring cameras&0.1723&\best{0.0711}\\}}{Mean FLIP over twelve held-out views per city at 400 pixels wide, with equal scene weights. A geographic buffer separates the test strip from the known route. Synthetic scoring cameras may see into the test region.}
\begin{cols}
\minihead{A different answer at each budget}
At 128 originals per block, PrefixSplat with synthetic views reduces mean FLIP by 9.0\% relative to block PRoGS across the three cities. Mean error falls in each city. At 64 originals the same comparison gives 2.5\% higher error overall. Known routes let us skip the search for scoring views.

\minihead{What transfers}
This geometry-only experiment tests offline ordering rather than proving that live allocation transfers to every drone trajectory. Separately, although a typical Near block hull keeps only six or seven vertices, 98.2\% to 99.6\% of hulls include 96 or 192—so any fixed menu omitting both discards choices nearly every block relies on.
\end{cols}

\Spread{Shared storage}{One camera must keep its surface when another zooms}
\begin{cols}
Because every camera $v$ requests a prefix $[0, N_v(b))$ starting at slot zero, their combined union in block $b$ collapses to one contiguous interval,
\[
 \bigcup_v [0,N_v(b))=[0,\max_v N_v(b)),
\]
giving a tight lower bound on distinct originals for any fixed order since the longest request automatically supplies all shorter ones.

Base-8 breaks that nesting whenever a wide camera draws the fitted surface while a telephoto lens promotes the same block to, say, 96 originals: replacing Base-8 in place changes the stationary wide image even though the wide camera never moved. Retaining both ranges strictly on conflicting blocks—a policy we call Dual-Pin—eliminates that cross-camera corruption completely.
\end{cols}
\Wide{pin}{\art{.97}{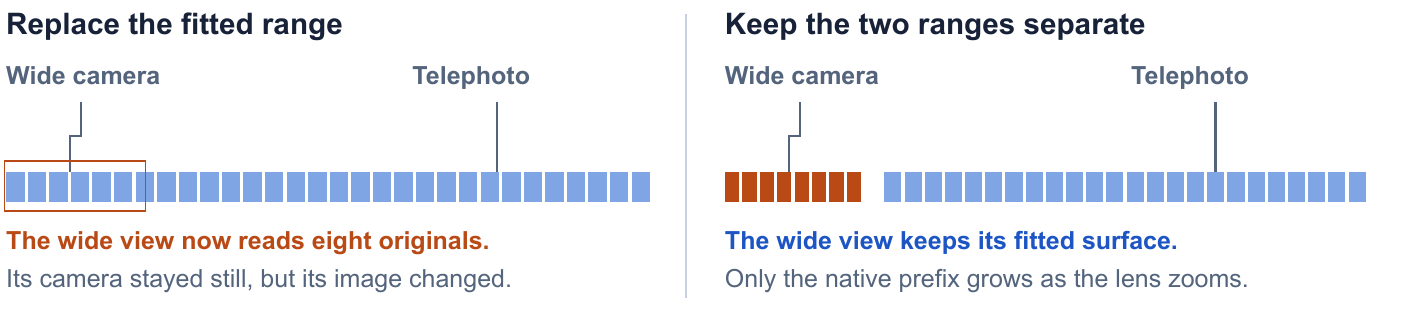}}{One illustrative block. Replacing the fitted surface changes what the wide lens reads. Dual-Pin holds eight fitted records alongside 96 originals, for 104 logical records. Each lens retains its own draw range.}
\Data{pins}{\tabwide{llrrrr}{Scene & Telephoto & Replace & Dual-Pin & Conflict only & All promoted\\\midrule
Truck&$2.2\times$&199.48&0.00&0.67\%&7.83\%\\
Truck&$3\times$&139.62&0.00&0.52\%&7.91\%\\
SciArt&$2.2\times$&117.05&0.00&0.27\%&7.19\%\\
SciArt&$3\times$&116.47&0.00&0.21\%&7.16\%\\}}{A stationary $0.55\times$ wide lens shares a camera center with each telephoto lens. Truck has eight paired views per row and SciArt twelve. Replace and Dual-Pin give peak channel changes on a 0--255 scale. The last two columns give extra modeled resident records relative to the union.}
\ifanon\input{cuda-table}\fi
\begin{cols}
\minihead{Logical records and physical memory}
Four synchronized cameras view Truck, Bicycle and Garden. Sharing a single range of originals reduces the distinct record count by 25.7\% to 29.8\% relative to keeping a copy for each requested level, averaged over sixteen poses per scene.

\ifanon At equal counts per block, PrefixSplat reduces mean FLIP against block PRoGS in all nine scene and lens-group comparisons. We average eight poses and pool the two wide cameras. The supplement reports each score and the scale adjustment for eight-splat requests.\fi

Physical GPU memory, however, changes in whole pages whenever a block crosses a tier boundary and older pages can remain live during camera turns; logical record counts omit page rounding, overlapping lifetimes, and upload traffic, so they cannot predict peak device allocation on their own.

On Truck, 85.76\% of shared blocks receive different requests across cameras: forcing both views to the shorter count raises telephoto FLIP from 0.0627 to 0.1679, whereas locking a stereo pair to their larger count adds zero resident originals while asking the shorter view to draw more.

\minihead{Two kinds of motion}
For a fractional request such as 35.4 originals, we draw 35 normally and scale the 36th splat's opacity by 0.4, giving continuous transitions across integer counts (before seven-bit quantization) at fixed depth order. Because fading one trailing original cannot smooth replacing all eight Base-8 primitives—and depth sorting can still cause separate jumps~\cite{radl2024stopthepop}—we also damp floor crossings explicitly.

Specifically, we smooth $\sqrt{V}$ and contrast separately with update weight $\beta$ and square the filtered visibility afterward. Over 40 moving frames, lowering $\beta$ from 1 to 0.35 roughly halves floor crossings per frame (from 266.28 to 132.85 on Truck and from 133.36 to 64.90 on SciArt), trading a small FLIP rise on Truck ($0.05799\to0.05898$) alongside an improvement on SciArt ($0.10638\to0.10327$).
\end{cols}

\ifanon\else
\ifhtmlmode
\subsection*{What each lens draws}
\else
\room{.14\textheight}\addvspace{16pt}\markboth{Shared storage}{}
\pdfbookmark[2]{What each lens draws}{lenswork}
\noindent{\sffamily\bfseries\fontsize{17}{20}\selectfont What each lens draws\par}
\fi
\Wide{workmap}{\art{.95}{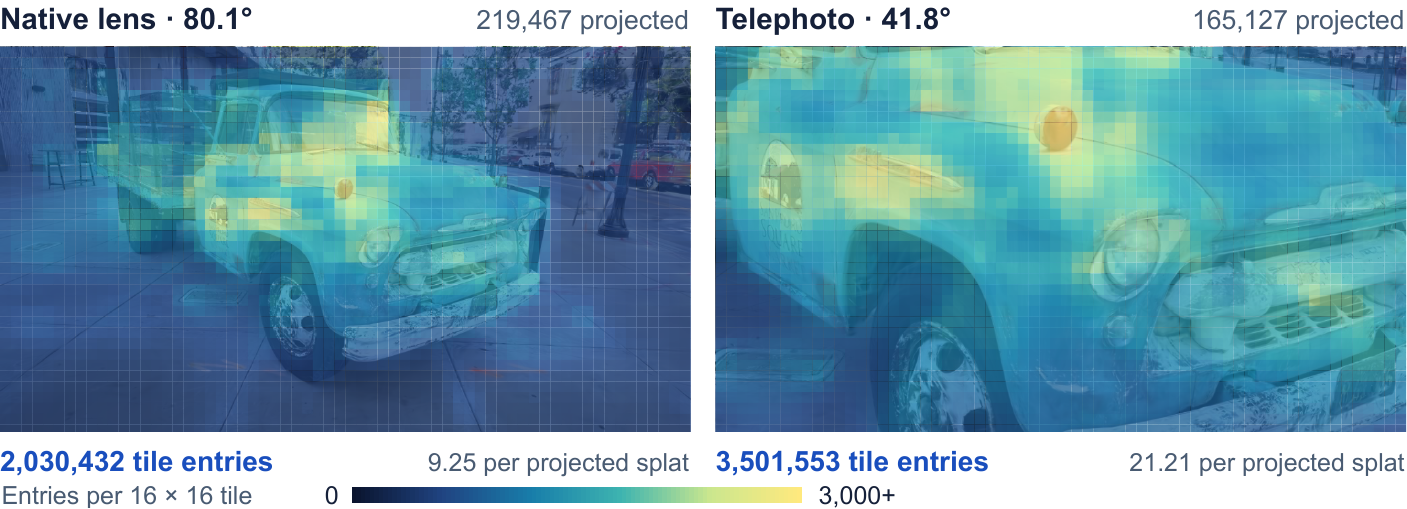}}{Tile lists in the two views from Figure~1. A projected splat contributes one entry to every $16\times16$ tile it touches. Both images use the same scale.}
\begin{cols}
The telephoto lens projects fewer splats. Each one covers more tiles on average, so the lens produces 1.72 times as many entries. These counts measure binning work. Section~\ref{sec:cost} reports GPU time separately.

\columnbreak
Both cameras share 2,013 blocks and request different lengths in 1,791 of them. The interactive X-ray follows one viewing direction across lenses and shows which block contributes most, how many splats blend at the pixel and where the reduced render loses detail.
\end{cols}
\minihead{Quality at the same per-block count}
\Wide{rigquality}{\art{.96}{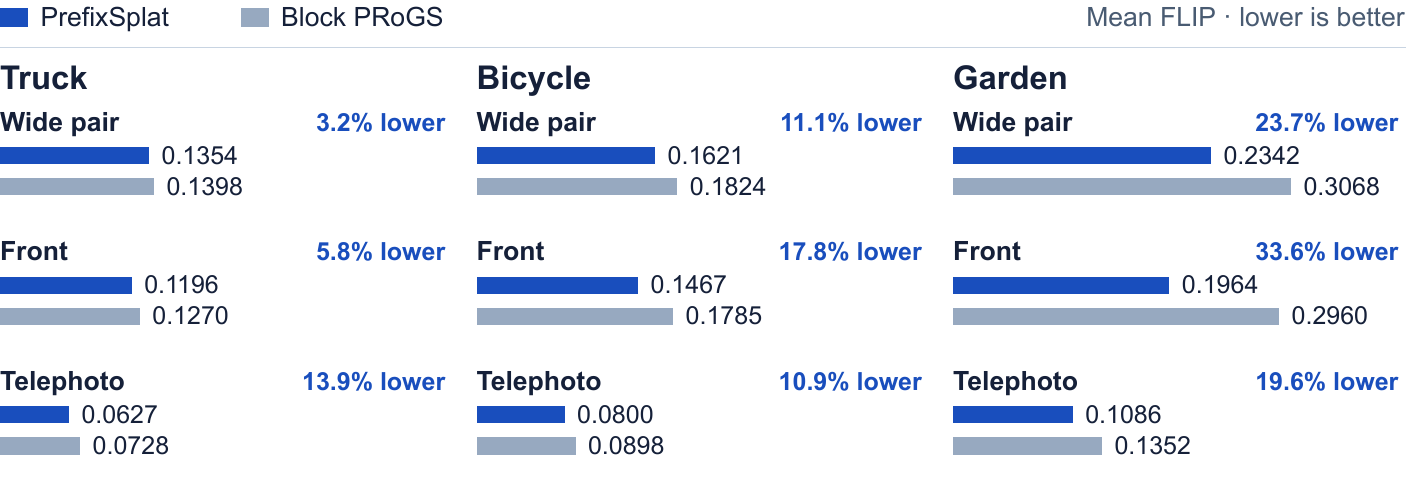}}{Four synchronized cameras on three scenes. Bars compare mean FLIP against full renders over eight poses. The wide pair averages the left and right cameras.}
\begin{cols}
In all nine comparisons, PrefixSplat brings the image closer to the full reconstruction. Telephoto error falls by 10.9\% to 19.6\% across scenes.

\columnbreak
Both methods draw the same count from each block. PrefixSplat also adjusts the footprint of an eight-splat request when a second lens requests more. Section~\ref{sec:ordering} isolates ordering alone.
\end{cols}
\fi
\Spread{Cost and limits}{What fits in a frame?}\label{sec:cost}
\begin{cols}
\minihead{Offline preparation}
\input{ordering-time}

\minihead{One selection call}
On MatrixCity, one single-threaded CPU selection pass ran in 216.3~$\mu$s (median, 30 repeats, preallocated scratch) for screen density vs.\ 522.4~$\mu$s for color and coverage.

\minihead{Eleven cameras on Metal}
Our Metal test \ifanon(supplement)\else(Table~\ref{metal})\fi{} runs the earlier one-byte core-radius redistribution over native donors (no visibility pass) on a 40-core M5 Max across eleven 4K cameras (91.24M pixels): at 128 splats, FLIP drops 0.0579 $\to$ 0.0413 (0.0423 original radius; 0.0010 from the byte), while at 30~Hz shifting uniform by two splats (24 vs.\ 22) flips the sign.
\end{cols}
\ifanon\else\input{metal}\fi
\begin{cols}
\minihead{Metal in motion and tile cost}
Across 16 moving poses (64 steps, no fallback), both fixed 30~Hz Metal arms met 33.33~ms on only 34/64 steps (p95 66.19 and 68.03~ms). Separately, matching splat counts hides raster fanout: on Mill~19, our tiled order touches 33.7\% more tile entries at half the records than fixed CityGaussian levels~\cite{liu2024citygaussian,liu2025citygaussianv2} (omitting CityGaussian's adaptive chunk selection).
\end{cols}

\input{cuda}
\begin{cols}
\ifanon
\minihead{Formal scope}
The supplement maps ten Lean modules to their stated assumptions, covering the shared range, linear pricing, and compositing arguments; curve fitting, coarse visibility estimates, and empirical rankings remain outside those proofs.
\else
\minihead{Scope of the formal results}
The companion Lean development verifies the shared-prefix bound, linear-pricing conditions, compositing sensitivity identity, and single-splat tail continuity within their stated models, while curve fitting, coarse grid resolution, and rendered quality rankings remain empirical.
\fi
\minihead{Conclusion}
Scaling physical AI to city-scale closed-loop sensor simulation requires rendering massive reconstructed worlds concurrently across heterogeneous camera rigs without retraining or duplicating memory. PrefixSplat shows that one training-free order per block serves every lens from one shared resident scene---lowering error in all nine four-camera lens-group tests, cutting distinct records by 25.7--29.8\%, and running at a median 51--52 FPS across eleven native 4K cameras (91.2M pixels/step, no upscaling) on one previous-generation NVIDIA L40S. At matched GPU time, one visibility pass lowered foreground error on all six multi-camera rigs against screen density with the first upgrade (10.1\% on average). At an equal tile limit, color and coverage had lower error than screen density, discrete levels, and offline curves in all 35 eligible conditions. Choosing the best rule for a new workload automatically remains open.
\ifanon\else
\minihead{Companion material}
The supplement documents all sampling schedules, complete allocation tables, CUDA sweeps, and proof assumptions across the ten core Lean modules, while the interactive web paper lets readers inspect each lens, scrub prefixes, vary background contrast and explore all 36 allocation conditions.
\minihead{Acknowledgments}
I thank Anthony Blake and Mike Zheng for helpful feedback on an earlier draft.
\fi
\minihead{Use of generative tools}
\input{assistance}
\end{cols}

%% file: requests.tex
\Wide{requests}{\art{.96}{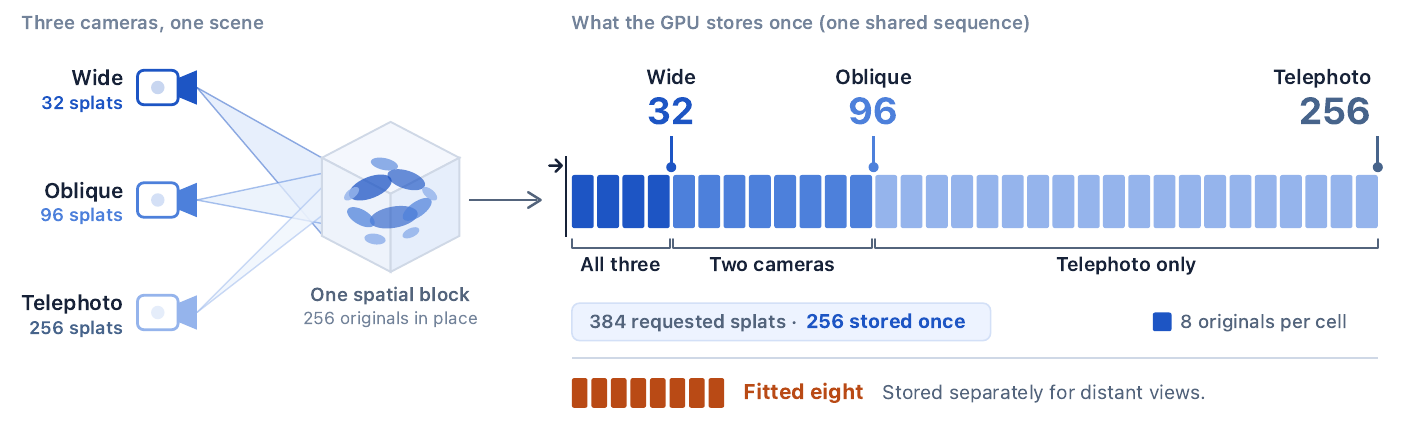}}{\prefixcap}

%% file: alg-prefixsplat.tex
% Color-matched Algorithm 1 for PrefixSplat v10.8 (colors match pipeline.pdf)
\ifanon
\begin{figure}[!t]
\begingroup\sffamily\fontsize{7.0}{8.6}\selectfont\renewcommand{\arraystretch}{1.12}%
\noindent\textbf{Algorithm 1}\enspace PrefixSplat: order once offline, select per camera online. Tags match Fig.~\ref{pipeline}.\par\vspace{1.5pt}
{\color{blue!35}\hrule height 0.8pt}\vspace{2pt}
\noindent\textbf{Req:} scene $\mathcal{G}$; 256-splat blocks $\mathcal{B}$; cameras $\mathcal{V}$; budget $K$.\quad\textbf{Ens:} shared order + zero-drift renders.\par\vspace{1.5pt}
{\color{slate!30}\hrule height 0.4pt}\vspace{1.5pt}
\begin{tabular*}{\linewidth}{@{}r@{\hspace{3pt}}p{.70\linewidth}@{\extracolsep{\fill}}r@{}}
{\color{slate}1:} & Partition $\mathcal{G}$ into Morton blocks $\mathcal{B}$; pick 8 views / NBV & {\fontsize{6.3}{7.5}\selectfont\bfseries\color{blue}\{order\}}\\
{\color{slate}2:} & Extend $k\!\in\!\{8,16,24,32,48,64\}$ by residual score $g$ & {\fontsize{6.3}{7.5}\selectfont\bfseries\color{blue}\{order\}}\\
{\color{slate}3:} & Split tail 65--256 into 4 subsets; rank by Sub-LMO & {\fontsize{6.3}{7.5}\selectfont\bfseries\color{blue}\{order\}}\\
{\color{slate}4:} & Fit Base-8 per dense block (6-round optical k-means++) & {\fontsize{6.3}{7.5}\selectfont\bfseries\color{orange}\{hull\}}\\
{\color{slate}5:} & Render 4 azimuths (B/W); get jump $\FirstUpgrade$ \& lower hull & {\fontsize{6.3}{7.5}\selectfont\bfseries\color{orange}\{hull\}}\\
{\color{slate}6:} & Fit clamped power-law $(A,p,f)$; pack 4-byte RD word & {\fontsize{6.3}{7.5}\selectfont\bfseries\color{orange}\{hull\}}\\
{\color{slate}7:} & \textbf{for} each live camera $v\in\mathcal{V}$ \textbf{do} & {\fontsize{6.3}{7.5}\selectfont\bfseries\color{teal}\{select\}}\\
{\color{slate}8:} & \enspace Project cores onto $64{\times}36$ grid; sweep $V=\mathbb{E}[T^2]$ & {\fontsize{6.3}{7.5}\selectfont\bfseries\color{teal}\{select\}}\\
{\color{slate}9:} & \enspace Solve price $\lambda$ for $N_v(b)=\operatorname{clip}((W/(\lambda c))^{1/p})$ & {\fontsize{6.3}{7.5}\selectfont\bfseries\color{teal}\{select\}}\\
{\color{slate}10:} & \enspace Smooth $\sqrt{V}$ \& contrast by $\beta$ for motion & {\fontsize{6.3}{7.5}\selectfont\bfseries\color{teal}\{select\}}\\
{\color{slate}11:} & \textbf{end for} & {\fontsize{6.3}{7.5}\selectfont\bfseries\color{teal}\{select\}}\\
{\color{slate}12:} & Resident $[0,\max_v N_v(b))$; pin Base-8 on conflicts & {\fontsize{6.3}{7.5}\selectfont\bfseries\color{plum}\{render\}}\\
{\color{slate}13:} & Render $v$ over $[0,\lfloor N_v(b)\rfloor)$ + tail fade (or Base-8) & {\fontsize{6.3}{7.5}\selectfont\bfseries\color{plum}\{render\}}\\
\end{tabular*}\par\vspace{2pt}
{\color{blue!35}\hrule height 0.8pt}%
\endgroup
\label{alg:prefixsplat}
\end{figure}
\else
\ifhtmlmode\par\else\par\addvspace{6pt}\noindent\begin{minipage}{\linewidth}\fi
\begingroup\sffamily\footnotesize\renewcommand{\arraystretch}{1.16}%
\noindent\textbf{Algorithm 1}\enspace PrefixSplat: order once offline, select independently per camera online. Stage tags match the colors of Fig.~\ref{pipeline}.\par\vspace{2pt}
{\color{blue!35}\hrule height 0.9pt}\vspace{2.5pt}
\noindent\textbf{Require:} 3D Gaussian scene $\mathcal{G}$; spatial blocks $\mathcal{B}$ (256 splats); camera rig $\mathcal{V}$; frame budget $K$\par
\noindent\textbf{Ensure:} One shared resident order + independent per-camera renders (zero cross-camera drift)\par\vspace{2pt}
{\color{slate!30}\hrule height 0.45pt}\vspace{2.5pt}
\begin{tabular*}{\linewidth}{@{}r@{\hspace{5pt}}l@{\extracolsep{\fill}}r@{}}
{\color{slate}1:} & Partition $\mathcal{G}$ into Morton blocks $\mathcal{B}$; select 8 scoring views (or tiled NBV) & {\scriptsize\bfseries\color{blue}\{offline order\}}\\
{\color{slate}2:} & Extend prefix $k\!\in\!\{8,16,24,32,48,64\}$ greedily via residual score $g$ & {\scriptsize\bfseries\color{blue}\{offline order\}}\\
{\color{slate}3:} & Split tail 65--256 into 4 disjoint subsets; rank by Sub-LMO transmittance & {\scriptsize\bfseries\color{blue}\{offline order\}}\\
{\color{slate}4:} & Fit 8 coarse Gaussians (Base-8) per dense block (6-round optical k-means++) & {\scriptsize\bfseries\color{orange}\{hull \& Base-8\}}\\
{\color{slate}5:} & Render 4 azimuths over black/white; compute jump $\FirstUpgrade$ and lower hull & {\scriptsize\bfseries\color{orange}\{hull \& Base-8\}}\\
{\color{slate}6:} & Fit power-law tail $(A,p,f)$ clamped in search; pack 4-byte RD word & {\scriptsize\bfseries\color{orange}\{hull \& Base-8\}}\\
{\color{slate}7:} & \textbf{for} each live camera $v\in\mathcal{V}$ \textbf{do} & {\scriptsize\bfseries\color{teal}\{live select\}}\\
{\color{slate}8:} & \quad Project tight cores onto $64{\times}36$ depth grid; sweep $V=\mathbb{E}[T^2]$ (or offline) & {\scriptsize\bfseries\color{teal}\{live select\}}\\
{\color{slate}9:} & \quad Solve shared price $\lambda$ for $N_v(b)=\operatorname{clip}((W/(\lambda c))^{1/p})$; jump $\FirstUpgrade$ & {\scriptsize\bfseries\color{teal}\{live select\}}\\
{\color{slate}10:} & \quad Smooth $\sqrt{V}$ and contrast by $\beta$ to damp Base-8 crossings in motion & {\scriptsize\bfseries\color{teal}\{live select\}}\\
{\color{slate}11:} & \textbf{end for} & {\scriptsize\bfseries\color{teal}\{live select\}}\\
{\color{slate}12:} & Resident originals per block $b \leftarrow [0,\max_v N_v(b))$; pin Base-8 on conflicts & {\scriptsize\bfseries\color{plum}\{Dual-Pin render\}}\\
{\color{slate}13:} & Render each camera $v$ over $[0,\lfloor N_v(b)\rfloor)$ + fractional tail fade (or Base-8) & {\scriptsize\bfseries\color{plum}\{Dual-Pin render\}}\\
\end{tabular*}\par\vspace{2.5pt}
{\color{blue!35}\hrule height 0.9pt}%
\endgroup
\ifhtmlmode\par\else\end{minipage}\par\addvspace{8pt}\fi
\fi

%% file: related.tex
\minihead{Training for several budgets}
Several methods train Gaussian scenes directly for multiple budgets: LapisGS adjusts layer opacity as detail increases~\cite{shi2025lapisgs}, GoDe jointly refines nested subsets for progressive decoding~\cite{disario2025gode}, CLOD-3DGS learns draw order~\cite{milef2025clod3dgs}, and Matryoshka Gaussian Splatting supervises a random prefix alongside the full model~\cite{guo2026matryoshka}.

\minihead{Ordering an existing scene}
For frozen scenes, PRoGS ranks splats by their estimated contribution to training views~\cite{zoomers2025progs}, while BudgetGS builds per-region sequences with a reserved global quota~\cite{li2026budgetgs}. PrefixSplat fixes one ordering per spatial block so heterogeneous lenses can stop at different counts within one resident range; we evaluate PRoGS inside the same blocks to isolate ordering directly.

\minihead{Spatial scale}
Multi-scale pipelines organize detail across partitions or trees: VastGaussian splits large scenes for parallel training~\cite{lin2024vastgaussian}, Scaffold-GS decodes attributes from view-dependent anchors~\cite{lu2024scaffold}, FLoD trains full representations per scale~\cite{seo2024flod}, and hierarchical or cluster systems vary detail locally~\cite{kerbl2024hierarchical,ren2025octreegs,yang2025v3dg,kulhanek2025lodge}. Here each camera varies its prefix length continuously inside a fixed partition.

\minihead{Coarse geometry}
Geometric simplifiers merge neighbors into fewer primitives: NanoGS pairs splats via moment matching~\cite{xiong2026nanogs}, Budgeted-GS builds a tree of moment-matched aggregates~\cite{wang2026budgetedgs}, and CVT-GS replaces each Voronoi cell with one learned Gaussian~\cite{li2026cvtgs}. PrefixSplat merges only the eight-splat floor, so upgrading to originals swaps representations and can briefly reduce coverage.

\minihead{Attribute compression}
Attribute codecs compress color orthogonally: CompGS quantizes spherical harmonics with a codebook~\cite{navaneet2024compgs}, while HAC models anchor distributions with a hash grid for entropy coding~\cite{chen2024hac}. Storing one small color table per block lets simultaneous requests of 32 and 96 originals amortize its fixed cost over all 96 distinct records.

%% file: cuda-table.tex
\Data{cuda}{\tabwide{lrrrrr}{Workload (NVIDIA L40S) & Full ms & Density + jump & Offline curve & Visibility & Color + coverage\\\midrule
Single-cam 4K (6-scene mean) & 2.52 & 2.05 / 0.08521 & \best{2.05 / 0.07997} & 2.07 / 0.09696 & 2.11 / 0.18706\\\midrule
Mill 19 · 4-cam (33.2 MP) & 13.43 & 8.69 / 0.10730 & 8.85 / 0.09818 & \best{8.78 / 0.09534} & 8.82 / 0.11091\\
Mill 19 · 7-cam (58.1 MP) & 21.25 & 13.88 / 0.08365 & 14.09 / 0.07771 & \best{13.92 / 0.07362} & 14.01 / 0.08173\\
Mill 19 · 11-cam 4K (91.2 MP) & 31.24 & 19.05 / 0.07314 & \best{19.82$^\dagger$ / 0.06772} & 19.12 / 0.07170 & 19.04 / 0.07692\\
MatrixCity · 4-cam (33.2 MP) & 13.84 & 9.24 / 0.05221 & 9.45$^\dagger$ / 0.05250 & \best{9.07 / 0.04791} & 8.92 / 0.06152\\
MatrixCity · 7-cam (58.1 MP) & 21.70 & 14.10 / 0.03702 & 14.19 / 0.03913 & \best{14.13 / 0.03046} & 14.05 / 0.03570\\
MatrixCity · 11-cam 4K (91.2 MP) & 30.13 & 19.42 / 0.02934 & 19.54 / 0.03183 & \best{19.53 / 0.02485} & 19.51 / 0.02819\\\midrule
Multi-cam mean (6 rigs, 2 scenes) & 21.93 & 14.07 / 0.06377 & 14.32 / 0.06118 & \best{14.09 / 0.05731} & 14.06 / 0.06583\\}}{Median GPU ms per rig frame / foreground FLIP. Lower is better. The baseline combines screen density and the first upgrade. Visibility uses one pass and color plus coverage uses two. The two marked offline results differ from one-pass time by more than 3\%.}

%% file: ordering-time.tex
On an Apple M5 Max, our optimized Rust implementation cuts eight-scene ordering time from 117.64 to 20.37 seconds ($5.78\times$) while producing bit-identical indices across every block. Each figure averages two paired runs per scene and excludes setup, proxy fitting, and file output; Section~A of the supplement lists the per-scene timings.

%% file: metal.tex
\Data{metal}{\tabwide{lrrrrrr}{Target & Uniform / core counts & Trials & Uniform ms & Core ms & FLIP change & Wins\\\midrule
10 Hz &128 / 128 &24&92.17&93.05&$-28.63\%$&11 / 11\\
20 Hz &48 / 44 &24&42.48&44.57&$-3.26\%$&9 / 11\\
30 Hz &24 / 20 &24&28.12&26.32&$+1.22\%$&5 / 11\\
30 Hz, second sweep &22 / 20 &32&24.23&24.23&$-1.63\%$&8 / 11\\}}{MatrixCity Aerial, pose 8. Median GPU milliseconds per rig for each arm. Negative change means less error under core redistribution. The second sweep matches medians to the displayed precision. These are fixed-view measurements.}

%% file: cuda.tex
\ifanon\else\input{cuda-table}\fi
\begin{cols}
\minihead{What a visibility pass buys}
We isolated the algorithmic choices in an offline CPU and Metal renderer. We then measured complete frames in our production CUDA renderer on an NVIDIA L40S. For a time match, the median frame times must agree within 3\%.

\textbf{One camera.} The offline curve reduced foreground FLIP relative to one-pass visibility in five of six 4K scenes. MatrixCity was the exception (0.08762 with visibility versus 0.09027 offline). Across the six scenes the offline curve reduced mean error by 6.1\% relative to screen density with the first upgrade.

\textbf{Several cameras.} One visibility pass reduced mean error by 9.1\% across the four matched comparisons with the offline curve, improving all four. Two other pairs fell outside the tolerance. Across all six rigs, the one-pass method reduced mean error by 10.1\% against density with the first upgrade and 12.9\% against two-pass color and coverage. Both comparisons met the time tolerance on every rig.

\ifanon\else
\end{cols}
\ifhtmlmode
\subsection*{Throughput and motion}
\else
\room{.14\textheight}\addvspace{16pt}\markboth{Motion and throughput}{}
\pdfbookmark[2]{Throughput and motion}{timing}
\noindent{\sffamily\bfseries\fontsize{17}{20}\selectfont Throughput and motion\par}
\fi
\begin{cols}
\fi
\minihead{Cost of visibility}  The one-pass grid took 0.15--0.20~ms, compared with 0.70--0.87~ms for two passes. At eleven synchronized 4K views, the one-pass method took 19.12--19.53~ms per rig frame (median). A single 4K pinhole camera using the offline curve took 1.39--2.97~ms.

\minihead{Can switching per frame improve quality?}
Even a selector that knew both outcomes could reduce error over the better fixed choice by only 2.64\% for single-camera 4K and 2.87\% for the four matched multi-camera rigs. These bounds compare the offline curve and one-pass visibility. A separate test compared the offline curve with two-pass color and coverage. Even perfect frame-by-frame choices offered less than 1.5\% improvement on the rigs.

\minihead{Motion and residency}
On the four-camera MatrixCity test, keeping the fitted surface resident reduced the maximum stationary pixel change from 0.600 to zero. The supplement reports the timing protocol and the 60-frame motion results for both scenes.
\end{cols}
\ifanon\else
\Data{cudaperf}{\tabwide{lrrr}{Camera configuration (moving, NVIDIA L40S) & Median (P50) ms & P95 ms & Equivalent median FPS\\\midrule
Single 1080p (90$^\circ$ pinhole, 6 scenes, offline curve) & 0.74--1.37 & 0.81--1.72 & \best{732--1,360}\\
Single 4K (90$^\circ$ pinhole, 6 scenes, offline curve) & 1.39--2.97 & 1.54--3.86 & \best{336--720}\\
4 $\times$ 4K (fisheye + pinhole, 2 scenes, one pass) & 8.78--9.07 & 10.46--11.23 & \best{110--114}\\
7 $\times$ 4K (fisheye + pinhole, 2 scenes, one pass) & 13.92--14.13 & 15.83--16.43 & \best{71--72}\\
11 $\times$ 4K (fisheye + pinhole, 2 scenes, one pass) & 19.12--19.53 & 21.48--22.83 & \best{51.2--52.3}\\}}{Whole-rig GPU time on the L40S during motion. Each configuration ran for three rounds of 100 timed steps. Equivalent frames per second use the median duration of a complete rig frame.}
\fi

%% file: assistance.tex
The algorithms, mathematical formulations, and core rendering implementations were designed and authored directly by the author. AI tools (OpenAI Codex and Google Gemini) assisted with Lean 4 formal verification, automated test execution and benchmark orchestration at scale, vector SVG diagram generation, and editorial layout. All rendered comparisons come directly from saved scene outputs while schematics illustrate the method, and the author takes full responsibility for the manuscript, proofs, and results.